\documentclass[
aps,prl,twocolumn,nofootinbib,amsmath,amssymb,
  nolongbibliography
]{revtex4-2}
\usepackage{amsmath,amssymb,bm,graphicx}

\usepackage{dcolumn}
\usepackage{epsfig}
\usepackage[usenames]{color}
\usepackage[colorlinks=true,citecolor=blue,linkcolor=blue,urlcolor=blue]{hyperref}
\usepackage{mathbbol}
\usepackage{epstopdf}
\usepackage[utf8]{inputenc}
\usepackage{stackrel}
\usepackage{mathrsfs}
\usepackage[most]{tcolorbox}
\usepackage{empheq}
\usepackage{xcolor, slashed, accents, multirow, caption, subcaption}
\tcbset{
  top=-5pt,
}

\newcommand{\bas}{\bar{\alpha}_s}
\newcommand{\as}{\alpha_s}
\newcommand{\wt}{\widetilde}
\newcommand{\eq}[1]{Eq.~(\ref{#1})}
\newcommand{\eqs}[1]{Eqs.~(\ref{#1})}
\newcommand{\un}[1]{\underline{#1}}
\newcommand{\Dpl}{\mathfrak{D}^{+}_{\omega}}
\newcommand{\Dmi}{\mathfrak{D}^{-}_{\omega}}

\begin{document}

\title{Multiparton Correlations in Orbital Angular Momentum at Small $x$}

\author{Brandon Manley}
\email[Email: ]{brandon.manley@uconn.edu}
\affiliation{Department of Physics, University of Connecticut, Storrs, Connecticut 06269, USA}

\begin{abstract}
Part of the proton's orbital angular momentum (OAM) arises from quark-gluon-quark and three-gluon correlations, which have no simple partonic interpretation. We separate the small-$x$ evolution for the OAM distributions into a Wandzura--Wilczek (WW) part, determined by the helicity distributions, and a genuine twist-3 part, generated by multiparton correlations. Analytically solving the evolution, we find that the latter is power suppressed compared to the WW part at asymptotically small $x$, though at Electron-Ion Collider kinematics the suppression depends strongly on the initial conditions.
\end{abstract}

\maketitle

\emph{Introduction}---How the proton's spin arises from its quarks and gluons remains one of the central open questions of hadronic physics. Since the European Muon Collaboration found that quark spins carry only a small fraction of it, setting off the ``spin crisis'' \cite{EuropeanMuon:1987isl, EuropeanMuon:1989yki}, four decades of experimental and theoretical effort have followed \cite{Leader:2013jra, Ji:2020ena}. Resolving the proton spin crisis is a flagship goal of the future Electron-Ion Collider (EIC) \cite{Accardi:2012qut, AbdulKhalek:2021gbh}.

In the Jaffe--Manohar decomposition \cite{Jaffe:1989jz}, the proton spin is shared among the helicities and orbital angular momenta (OAM) of its quarks and gluons,
\begin{align} \label{JM}
  \frac{1}{2} = \int_0^1 \! dx \left[ \frac{1}{2}\Delta\Sigma(x) + \Delta g(x) + L_{q+\bar q}(x) + L_g(x) \right].
\end{align}
Here $x$ is the longitudinal momentum fraction of the parton, $\Delta\Sigma$ and $\Delta g$ are the quark and gluon helicity parton distribution functions (hPDFs), and $L_{q+\bar q}$ and $L_g$ are the quark and gluon OAM distributions.

The four terms in \eq{JM} are known very unequally. Polarized deep-inelastic scattering (DIS) and polarized proton-proton collisions constrain the hPDFs for $x \gtrsim 5\times 10^{-3}$ \cite{deFlorian:2014yva, Nocera:2014gqa, Cocuzza:2022jye}, and the EIC will extend that range down to $x \sim 10^{-4}$ with much higher precision. The OAM distributions, by contrast, have never been constrained by data, and processes sensitive to them have been proposed only within the last decade \cite{Ji:2016jgn, Hatta:2016aoc, Bhattacharya:2022vvo, Bhattacharya:2023hbq, Bhattacharya:2024sck, Kovchegov:2024wjs, Bhattacharya:2026qnd}. They are now the frontier of the proton spin puzzle, in part because orbital motion is richer than helicity. The hPDFs can be understood as a partonic density, but the OAM distributions also contain correlations among three partons \cite{Hatta:2012cs}, which have no counterpart in the helicity sector and no simple partonic interpretation.

This frontier is especially important for the small $x$ region of \eq{JM}. Bartels, Ermolaev, and Ryskin (BER) first resummed the double logarithms $\as \ln^2(1/x)$ and $\as \ln(1/x) \ln(Q^2/\Lambda^2)$ in the hPDFs \cite{Bartels:1995iu, Bartels:1996wc}, with $\as$ the strong coupling, which we refer to as the double-logarithmic approximation (DLA). They showed that the hPDFs grow as a power of $1/x$,
\begin{align}  \label{pl}
    \Delta \Sigma(x) \sim \Delta g(x) \sim x^{-\alpha_h},
\end{align}
with intercept $\alpha_h > 0$. The small-$x$ region could therefore carry a substantial share of the proton spin, yet arbitrarily small $x$ lies beyond the reach of any experiment, the EIC included. The spin budget in \eq{JM} can be understood only with theoretical control of all four distributions there, and small-$x$ evolution provides that control by predicting how distributions measured at the smallest accessible $x$ continue toward $x \to 0$.

Over the past decade, the color dipole formalism developed for unpolarized scattering at small $x$ \cite{Mueller:1993rr, Balitsky:1995ub, Kovchegov:1999yj, Jalilian-Marian:1997jhx, Iancu:2000hn} has been adapted to the polarized case \cite{Kovchegov:2015pbl, Kovchegov:2016zex, Kovchegov:2016weo, Cougoulic:2022gbk}, in what we call the light-cone operator treatment (LCOT). The LCOT reproduces BER's results up to minor discrepancies starting at four loops \cite{Borden:2023ugd, Borden:2025ehe} and successfully describes polarized DIS and proton-proton data at small $x$ \cite{Adamiak:2021ppq, Adamiak:2023yhz, JAMCollaborationSmall-xAnalysisGroup:2025tfa, Manley:2026xot}.

Extending this program to orbital motion requires confronting the multiparton correlations that the OAM distributions contain. Using the Quantum Chromodynamics (QCD) equations of motion, Ref.~\cite{Hatta:2012cs} showed that each OAM distribution splits into a Wandzura--Wilczek (WW) part \cite{Wandzura:1977qf}, determined by integrals of the hPDFs and unpolarized PDFs, and a ``genuine'' twist-3 part built from quark-gluon-quark and three-gluon correlators. In the DLA, one has \cite{Boussarie:2019icw}
\begin{subequations} \label{HY_asy}
\begin{align}
  L_{q+\bar q}(x) &=  - \Delta\Sigma(x) + L_{q+\bar q}^{\rm gen}(x) ,  \\
  L_g(x) &=- 2 \Delta g(x) + L_{g}^{\rm gen}(x) ,
\end{align}
\end{subequations}
where $L_{q+\bar q}^{\rm gen}, L_{g}^{\rm gen}$ are the genuine twist-3 OAM distributions, and terms with unpolarized distributions, which lie beyond the DLA, have been dropped. The genuine parts measure correlations among three partons. The same quark-gluon-quark operator underlies single transverse-spin asymmetries \cite{Efremov:1984ip, Qiu:1991pp, Hatta:2019csj}, but little else is known about these distributions beyond their one-loop evolution in $Q^2$ \cite{Hatta:2019csj}.

Earlier small-$x$ studies captured only part of this structure. Reference~\cite{Hatta:2018itc} found from one-loop evolution in $Q^2$ that the OAM distributions and hPDFs are of similar size and opposite sign at small $x$, and Ref.~\cite{Boussarie:2019icw} derived the WW terms of \eqs{HY_asy} by extending the approach of BER. Both studies kept only the WW part. Recently, LCOT studies of the OAM distributions \cite{Kovchegov:2023yzd, Manley:2024pcl, Becker:2026xcp} included the genuine twist-3 terms in principle but did not separate them from the WW parts. Whether multiparton correlations remain as important as helicity for orbital motion at small $x$ has therefore remained an open question.

In this work, we answer this question within the LCOT formalism. We work in the DLA and in the large-$N_c\&N_f$ limit, with $N_c$ and $N_f$ the number of quark colors and flavors, respectively. We show that small-$x$ evolution of the OAM distributions separates exactly, to all orders in the DLA, into a WW part and a genuine twist-3 part that evolves autonomously. Solving the genuine twist-3 evolution analytically, we find that it grows as a power of $1/x$, with an intercept roughly half of the helicity one. Multiparton correlations are therefore power suppressed in small-$x$ OAM, which provides the first justification of the WW approximation at asymptotically small $x$. At sufficiently small $x$, the OAM distributions, and hence the small-$x$ integrand of the spin sum rule, are determined by the helicity PDFs. In the EIC range, however, the size of the suppression depends strongly on the initial conditions of the evolution, so multiparton correlations need not be small there.

\emph{OAM distributions at small $x$}---At small $x$, spin-dependent scattering is naturally described by polarized dipole amplitudes \cite{Kovchegov:2015pbl, Cougoulic:2022gbk}, which come from a quark-antiquark pair, or dipole, scattering off a longitudinally polarized target. The helicity PDFs follow from these amplitudes integrated over the impact parameter of the dipole \cite{Kovchegov:2015pbl, Cougoulic:2022gbk, Borden:2024bxa}, whereas the OAM distributions follow from their first impact-parameter moments, which we refer to as ``moment'' amplitudes. Both depend on the dipole size $x_{10} = |\un x_{1} - \un x_{0}|$, with $\un x_1$ and $\un x_0$ the transverse positions of the quark and antiquark, and on the center-of-mass energy squared $s$ of the dipole-proton system.

In the large-$N_c\&N_f$ limit, there are four ``helicity'' amplitudes, $\bm h = (Q, \wt G, G_2, \wt Q)$ \cite{Kovchegov:2015pbl, Kovchegov:2017lsr,
Borden:2024bxa, Cougoulic:2022gbk, Borden:2025ehe}, and six moment amplitudes, $\bm m = (I_3, \wt I_3, I_4, I_5, \wt I, I_E)$ \cite{Becker:2026xcp}. In terms of these amplitudes, the helicity PDFs and OAM distributions can be computed via \cite{Cougoulic:2022gbk, Borden:2024bxa, Becker:2026xcp}
\begin{subequations}\label{PDFs} 
\begin{align} 
  \Delta\Sigma(x) &= \frac{N_f}{\as\pi^2}\wt Q \,, \quad\quad\;\; \Delta g(x) = \frac{2N_c}{\as\pi^2}G_2 \,, \\
  L_{q+\bar q}(x) &= \frac{2N_f}{\as\pi^2}\wt I \,, \quad L_g(x) = -\frac{2N_c}{\as\pi^2}\big(2I_4 + 3I_5\big),
\end{align}
\end{subequations}
where each amplitude is evaluated at $x_{10}^2 = 1/Q^2$ and $s = Q^2/x$. In the DLA, these amplitudes obey the evolution equations \cite{Kovchegov:2015pbl, Cougoulic:2022gbk, Borden:2024bxa, Kovchegov:2023yzd, Becker:2026xcp}
\begin{align}
    \begin{pmatrix}
        \bm h \\
        \bm m 
    \end{pmatrix}
    &= 
    \begin{pmatrix}
        \bm h \\
        \bm m
    \end{pmatrix}_0
    + \bar \alpha_s \, \mathcal{K}_{\rm UV} \otimes 
    \begin{pmatrix}
        A_{hh} & 0  
        \\ 
        0 & 0
    \end{pmatrix}
    \begin{pmatrix}
        \bm h \\
        \bm m 
    \end{pmatrix}
    \notag \\ &  \hspace{1.5cm}
    + \bar \alpha_s \, \mathcal{K}_{\rm UV} \otimes 
    \begin{pmatrix}
        B_{hh} & 0  
        \\ 
        B_{mh} & B_{mm}
    \end{pmatrix}
    \begin{pmatrix}
        \bm \Gamma_h \\
        \bm \Gamma_m 
    \end{pmatrix}
    \notag \\  &  \hspace{1.5cm}
     + \bar \alpha_s \, \mathcal{K}_{\rm IR} \otimes 
    \begin{pmatrix}
        C_{hh} & 0  
        \\ 
        C_{mh} & C_{mm}
    \end{pmatrix}
    \begin{pmatrix}
        \bm h \\
        \bm m 
    \end{pmatrix},
    \label{evol}
\end{align}
where $\bar \alpha_s = \alpha_s N_c / (2\pi)$ and the $A, B, C$'s are constant matrices, given in \eqs{mats}. Since the helicity amplitudes do not depend on the moments, the mixing matrices are block lower-triangular. The first term on the right-hand side of \eq{evol} denotes the initial condition. The remaining terms describe one step of evolution, in which the parent dipole of size $x_{10}$ emits a soft quark or gluon at transverse position $\un x_2$, producing daughter dipoles of sizes $x_{21}$ and $x_{20}$. The kernels $\mathcal{K}_{\rm UV}$ and $\mathcal{K}_{\rm IR}$ resum the double logarithms of energy from the ultraviolet (UV), $x_{21} \ll x_{20} \sim x_{10}$, and infrared (IR), $x_{21} \sim x_{20} \gg x_{10}$, regions, which arise from longitudinal-momentum and lifetime ordering \cite{Kovchegov:2015pbl}. The ``neighbor'' amplitudes $\bm\Gamma$, which depend on both the daughter and parent dipole sizes, are auxiliary amplitudes necessary to enforce lifetime ordering \cite{Kovchegov:2015pbl, Cougoulic:2022gbk}.

\emph{Separation of the WW and genuine twist-3 parts}---Equations~(\ref{HY_asy}) suggest that part of each moment amplitude is fixed by the helicity amplitudes. We therefore write
\begin{align} \label{split}
    \bm m = \bm m^{\rm gen} + M \bm h,
\end{align}
with a constant $6\times 4$ matrix $M$. We split the neighbor amplitudes in the same way, $\bm\Gamma_m = \bm\Gamma^{\rm gen} + M\bm\Gamma_h$. Substituting \eq{split} (and the neighbor analog) into \eq{evol}, we find that $\bm h$ and $\bm \Gamma_h$ enter the evolution of $\bm m^{\rm gen}$ only through the combination $X_{mh} - M X_{hh} + X_{mm} M$, with $X = A, B, C$. Hence, $\bm m^{\rm gen}$ evolves without input from the helicity amplitudes if and only if
\begin{align} \label{m_rel}
    X_{mh} = M X_{hh} - X_{mm} M \quad \text{for } X = A,B,C.
\end{align}
Equivalently, the change of basis $(\bm h, \bm m) \to (\bm h, \bm m - M\bm h)$ must block-diagonalize all three mixing matrices ($A,B,C$) at once.

Equation~(\ref{m_rel}) comprises 72 linear equations for the 24 entries of $M$, so a solution need not exist. Nevertheless, it has exactly one solution,
\begin{align} \label{M}
  M\bm h = \Big( -G_2,\, -G_2,\, -\tfrac{1}{2}G_2,\, G_2,\, -\tfrac{1}{2}\wt Q,\, G_2 \Big).
\end{align}
Thus, $\bm h$ and $\bm m^{\rm gen}$ evolve independently to all orders in the DLA.

Two features of \eq{M} deserve emphasis. First, the columns of $M$ multiplying $Q$ and $\wt G$ vanish. We did not impose this, yet it is exactly what \eqs{HY_asy} require, since only $\wt Q$ and $G_2$ enter $\Delta\Sigma$ and $\Delta g$ in \eqs{PDFs}. Furthermore, one can explicitly check that using $\bm m = M \bm h$ in \eqs{PDFs} reproduces the WW terms of \eqs{HY_asy}. Second, a single $M$ block-diagonalizes three independent mixing matrices. The QCD equations of motion behind the split of Ref.~\cite{Hatta:2012cs} lead one to expect this, since the WW part is a functional of twist-two distributions while the genuine twist-3 operators renormalize among themselves. Equation~(\ref{m_rel}) confirms that small-$x$ evolution respects this structure to all orders in the DLA.

In the new basis, \eqs{split} and \eqref{m_rel} turn \eq{evol} into
\begin{align}
    \begin{pmatrix}
        \bm h \\
        \bm m^{\rm gen}
    \end{pmatrix}
    &= 
    \begin{pmatrix}
        \bm h \\
        \bm m^{\rm gen}
    \end{pmatrix}_0
    + \bar \alpha_s \, \mathcal{K}_{\rm UV} \otimes 
    \begin{pmatrix}
        A_{hh} & 0  
        \\ 
        0 & 0
    \end{pmatrix}
    \begin{pmatrix}
        \bm h \\
        \bm m^{\rm gen}
    \end{pmatrix}
    \notag \\ &  \hspace{0.5cm}
    + \bar \alpha_s \, \mathcal{K}_{\rm UV} \otimes 
    \begin{pmatrix}
        B_{hh} & 0  
        \\ 
        0 & B_{mm}
    \end{pmatrix}
    \begin{pmatrix}
        \bm \Gamma_h \\
        \bm \Gamma^{\rm gen}
    \end{pmatrix}
    \notag \\  &  \hspace{0.5cm}
     + \bar \alpha_s \, \mathcal{K}_{\rm IR} \otimes 
    \begin{pmatrix}
        C_{hh} & 0  
        \\ 
        0 & C_{mm}
    \end{pmatrix}
    \begin{pmatrix}
        \bm h \\
        \bm m^{\rm gen}
    \end{pmatrix}.
    \label{evol_split}
\end{align}
Hence, \eqs{HY_asy} hold at small $x$, with
\begin{subequations} \label{tw3_oam} 
\begin{align} 
  L^{\rm gen}_{q+\bar q}(x) &= \frac{2N_f}{\as\pi^2}\wt I^{\rm gen} \,, 
  \\
  L^{\rm gen}_g(x) &= -\frac{2N_c}{\as\pi^2}\big(2I_{4}^{\rm gen} + 3I_{5}^{\rm gen}\big).
\end{align}
\end{subequations}

\emph{Asymptotic behavior of the genuine twist-3 part}---Since \eq{evol_split} is linear, it can be solved analytically. Following Refs.~\cite{Borden:2023ugd, Manley:2024pcl, Borden:2025ehe}, we write the genuine twist-3 moment amplitudes as a double inverse Laplace transform,
\begin{align} \label{lap}
  \bm m^{\rm gen}(x_{10}^2, s) = \int \! \frac{d\omega \, d\gamma}{(2\pi i)^2} \, (s x_{10}^2)^{\omega \sqrt{\bas}} (x_{10}^2 \Lambda^2)^{-\gamma \sqrt{\bas}} \, \bm m^{\rm gen}_{\omega\gamma} ,
\end{align}
with $\Lambda$ an IR cutoff and both contours running parallel to the imaginary axes to the right of all singularities of the image $\bm m^{\rm gen}_{\omega\gamma}$. At $x_{10}^2 = 1/Q^2$ and $s = Q^2/x$, the two powers become $(1/x)^{\omega\sqrt{\bas}}$ and $(Q^2/\Lambda^2)^{\gamma\sqrt{\bas}}$. Substituted into the evolution equations, \eq{lap} turns them into algebraic equations for the image (see End Matter). For constant initial conditions $\bm m^{\rm gen}_0 = \bm g$, solving \eq{evol_split} for the image, one finds
\begin{align} \label{image}
  \bm m^{\rm gen}_{\omega\gamma} = \left( \gamma - (\Dpl)^{-1} C_{mm} \right)^{-1} (\Dpl)^{-1} \, \bm g \,,
\end{align}
where
\begin{align} \label{Dpl}
  \Dpl = \frac{1}{2} \left[ \omega + \left( \omega^2 - 4 B_{mm} \right)^{1/2} \right]
\end{align}
with the branch of the matrix square root fixed by $\Dpl \to \omega$ at large $\omega$.

At small $x$, the $\omega$ integral in \eq{lap} is dominated by the rightmost singularity of the image, which determines the intercept. For $\omega > 0$, the only singularities of \eq{image} come from $\Dpl$, which has square-root branch points where $\omega^2$ equals four times an eigenvalue of $B_{mm}$. The eigenvalues of $B_{mm}$ are $\pm\sqrt{\lambda}$ and $0$, with 
\begin{align}
    \lambda = 1 -  \frac{N_f}{2N_c}.
\end{align}
For every $N_f < 2N_c$, the rightmost branch point therefore lies at $\omega = 2\lambda^{1/4}$, and both genuine twist-3 OAM distributions grow as
\begin{align} \label{w3}
  L^{\rm gen}_{q+\bar q}(x) \sim \, L^{\rm gen}_g(x) \sim x^{-\alpha^{\rm gen}} \,,
\end{align}
with the common intercept
\begin{align} \label{a_gen}
    \alpha^{\rm gen} = 2 \left( 1 - \frac{N_f}{2N_c} \right)^{1/4} \sqrt{\bar \alpha_s}.
\end{align}
For $N_f = 2N_c$, the genuine twist-3 part does not grow as a power of $1/x$ at all. 

\begin{figure}[ht!]
  \centering
  \includegraphics[width=\columnwidth]{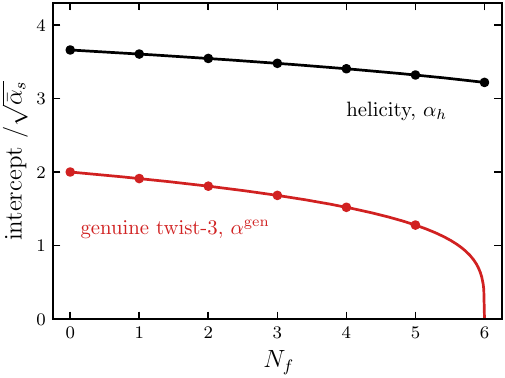}
  \caption{Intercepts of the helicity PDFs (black) and of the genuine twist-3 OAM distributions (red) in units of $\sqrt{\bas}$, as functions of $N_f$ at $N_c = 3$. The curves are the analytic results of Refs.~\cite{Borden:2023ugd, Borden:2025ehe} (helicity) and \eq{a_gen} (genuine twist-$3$). Circles mark the intercepts at integer $N_f$.}
  \label{fig:int}
\end{figure}

The WW part, by contrast, grows with the helicity intercept $\alpha_h$ of \eq{pl}, which exceeds $\alpha^{\rm gen}$ by a factor of roughly $1.8$ to $2.5$ for $0 \le N_f \le 5$. Using the analytic results for the helicity intercept from Refs.~\cite{Borden:2023ugd, Borden:2025ehe} (see also Refs.~\cite{Boussarie:2019icw, Adamiak:2023okq}), we plot both $\alpha^{\rm gen}$ and $\alpha_h$ as a function of $N_f$ for $N_c=3$ in Fig.~\ref{fig:int}. As $x\to 0$, the ratios of the genuine twist-3 to the WW parts therefore fall as a power of $x$,
\begin{align} \label{supp}
  \frac{L^{\rm gen}_{q+\bar q}(x)}{L^{\rm WW}_{q+\bar q}(x)} \,\sim \; \frac{L^{\rm gen}_g(x)}{L^{\rm WW}_g(x)} \;\sim\; x^{\alpha_h - \alpha^{\rm gen}} \,,
\end{align}
with $\alpha_h - \alpha^{\rm gen} \approx 1.8 \sqrt{\bar \alpha_s}$ at $N_f = 3$. The gap is due entirely to the UV term $A_{hh}$, which has no counterpart in the genuine twist-3 sector. Since $B_{hh}$ and $B_{mm}$ share the nonzero eigenvalues $\pm\sqrt{\lambda}$, removing $A_{hh}$ from \eq{evol_split} would give the hPDFs exactly the intercept $\alpha^{\rm gen}$.

\begin{figure}[ht!]
  \centering
  \includegraphics[width=\columnwidth]{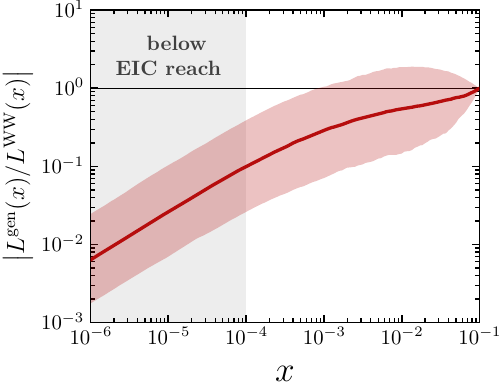}
  \caption{Absolute value of the ratio of the genuine twist-3 to the WW part of the total (quark plus gluon) OAM distribution at $Q^2 = 10$~GeV$^2$, from the analytic solutions of \eq{evol_split} at fixed coupling $\alpha_s = 0.25$, $N_c = N_f = 3$ and $\Lambda = 1$~GeV. The ensemble consists of 1000 random sets of constant initial conditions at $x_0 = 0.1$, chosen such that the ratio equals one there (see text). The solid line is the ensemble median, and the band contains the central 68\% of the ensemble. The shaded region, $x < 10^{-4}$, lies below the projected reach of the EIC.}
  \label{fig:main}
\end{figure}

Equation~\eqref{supp} is an asymptotic statement. To see how quickly it sets in, Fig.~\ref{fig:main} shows the ratio of the genuine twist-3 to the WW part of the total OAM as a function of $x$ at $Q^2 = 10$~GeV$^2$. Both parts follow from the analytic solutions of \eq{evol_split}, \eqs{lap} and \eqref{image} for the genuine twist-3 part and Ref.~\cite{Borden:2025ehe} for the helicity amplitudes that determine the WW part, with the remaining $\omega$ integral evaluated numerically. To isolate the effect of evolution, we set the two parts equal at $x = 0.1$, separately for quarks and gluons, and draw the remaining initial amplitudes uniformly from $[-10, 10]$. This range is consistent with the results of the polarized small-$x$ global analyses in Refs.~\cite{Adamiak:2021ppq, Adamiak:2023yhz, JAMCollaborationSmall-xAnalysisGroup:2025tfa, Manley:2026xot}. 
The ratio is invariant under a common rescaling of all amplitudes, so any symmetric interval gives the same result. Across the EIC range, the ratio depends strongly on the initial conditions. Its median falls to about $0.1$ at $x = 10^{-4}$, but the upper edge of the $68\%$ band stays near unity down to $x \approx 10^{-3}$. Between $x = 10^{-4}$ and $10^{-6}$, beyond the projected reach of the EIC, the whole band falls by more than another order of magnitude with a common slope, as \eq{supp} predicts.

\emph{Consequences for the proton spin and OAM measurements}---Neglecting the genuine twist-3 part in \eqs{HY_asy}, the integrand of \eq{JM} becomes
\begin{align} \label{density}
  \frac{1}{2}\Delta\Sigma(x) + \Delta g(x) + &L_{q+\bar q}(x) + L_g(x)
  \notag \\ & \simeq - \frac{1}{2}\Delta\Sigma (x) - \Delta g(x).
\end{align}
Equation~(\ref{density}) becomes increasingly accurate as $x$ decreases, with corrections beyond the DLA at relative order $\alpha_h \sim \sqrt{\as}$ \cite{Boussarie:2019icw}. The OAM overcompensates the helicity, so the net small-$x$ contribution to the proton spin equals the helicity contribution with the opposite sign, as found earlier in the WW approximation \cite{Boussarie:2019icw}. Our results show that this conclusion survives the inclusion of the genuine twist-3 terms at asymptotically small $x$.

Figure~\ref{fig:main} also shows that the asymptotic suppression does not make multiparton correlations unobservable at the EIC. In that range their size is set by the initial conditions near $x\sim 0.1$, and when the genuine twist-3 initial conditions are as large as the WW part they can remain comparable across the EIC range. The genuine twist-3 part could therefore contribute sizably to the elastic dijet and meson observables proposed to measure OAM at small $x$ \cite{Bhattacharya:2022vvo, Bhattacharya:2024sck, Kovchegov:2024wjs, Kovchegov:2026lik}, a question we leave for future study. Below the smallest measured $x$, by contrast, any genuine twist-3 contribution present there falls relative to the WW part by about a factor of four per decade in $x$ at $\alpha_s = 0.25$, nearly independently of the input.

\emph{Summary and outlook}---We have shown that small-$x$ evolution of the OAM distributions separates exactly, to all orders in the DLA at large $N_c\&N_f$, into a WW part driven by helicity and a genuine twist-3 part generated by multiparton correlations. The latter grows with roughly half the helicity intercept, so its ratio to the WW part vanishes as a power of $x$ as $x\to0$. Multiparton correlations are thus power suppressed in small-$x$ OAM, which justifies the WW approximation at asymptotically small $x$. Below the EIC range, the small-$x$ integrand \eqref{density} of the spin sum rule is determined by the hPDFs up to a power suppressed remainder. Measurements of the hPDFs at the EIC, combined with small-$x$ evolution, therefore also determine the small-$x$ OAM. Within the EIC range, by contrast, the size of the suppression depends on the initial conditions, so OAM observables there may still be sensitive to multiparton correlations.

Our results also clarify the only other study of the genuine twist-3 OAM distributions, the one-loop collinear evolution of Ref.~\cite{Hatta:2019csj}, which found that evolution from $Q^2 = 1$ to $10$~GeV$^2$ generates singular small-$x$ behavior even from regular inputs. This growth is the one-loop precursor of the power law in \eq{w3}. Expanding \eq{image} at large $\omega$, the one-loop anomalous-dimension matrix of the genuine amplitudes at small Mellin moment $N$ is $\bas C_{mm}/N$. Its largest eigenvalue lies below that of the helicity sector, so the genuine part already grows more slowly than the WW part under one-loop evolution in $Q^2$. A detailed comparison with collinear twist-3 evolution \cite{Braun:2009mi, Hatta:2019csj} will be presented in a longer publication \cite{Manley:inprep}.

Our results hold in the DLA at large $N_c\&N_f$. Since the twist decomposition of Ref.~\cite{Hatta:2012cs} follows from the QCD equations of motion, we expect a similar separation beyond these limits. Whether the factor of two between $\alpha_h$ and $\alpha^{\rm gen}$ survives beyond the DLA and at finite $N_c$ remains an important open question.

Finally, the difference between the Ji and Jaffe--Manohar definitions of OAM is itself a genuine twist-3 contribution \cite{Hatta:2012cs, Hatta:2019csj}. Applying the LCOT formalism to it would show whether it is also suppressed at small $x$. We leave this question for future work.

\begin{acknowledgments}
The author would like to thank S.~Bhattacharya, Y.~Hatta, and Y.~V.~Kovchegov for helpful discussions, and for reviewing drafts of this work. The author also acknowledges the use of Claude in the preparation of this manuscript. This work is supported by the U.S. National Science Foundation under Grant No.~PHY-2609761. 
\end{acknowledgments}

%

\section*{End Matter}

\emph{Solution of the genuine twist-3 moment evolution}---The nonzero blocks of the mixing matrices in \eq{evol} are \cite{Kovchegov:2015pbl, Cougoulic:2022gbk, Borden:2024bxa, Kovchegov:2023yzd, Becker:2026xcp}
\begin{widetext}
\begin{subequations} \label{mats}
\begin{align}
  A_{hh} &= \begin{pmatrix} \frac32 & 2 & 3 & 0 \\ 0 & 3 & 2 & -\frac{N_f}{2N_c} \\ 0 & 0 & 0 & 0 \\ 0 & 0 & 0 & 0 \end{pmatrix} , \qquad
  B_{hh} = \begin{pmatrix} -1 & 2 & 2 & 0 \\ -\frac{N_f}{4N_c} & 1 & 2 - \frac{N_f}{2N_c} & 0 \\ 0 & 0 & 0 & 0 \\ 0 & 0 & 0 & 0 \end{pmatrix} , \qquad
  C_{hh} = \begin{pmatrix} \frac12 & 0 & 1 & 0 \\ -\frac{N_f}{4N_c} & 0 & -\frac{N_f}{2N_c} & 0 \\ 0 & 2 & 4 & 0 \\ -1 & 0 & -2 & 0 \end{pmatrix} , \label{mats_hh}
  \\
  B_{mh} &= \begin{pmatrix} 0 & 0 & -1 & 0 \\ 0 & 0 & \frac{N_f}{4N_c} - 1 & 0 \\ 0 & 0 & 0 & 0 \\ 0 & 0 & 0 & 0 \\ 0 & 0 & 0 & 0 \\ 0 & 0 & 0 & 0 \end{pmatrix} , \qquad
  B_{mm} = \begin{pmatrix} -1 & 2 & -2 & 1 & 0 & 0 \\ -\frac{N_f}{4N_c} & 1 & \frac{N_f}{2N_c} - 2 & 1 - \frac{N_f}{4N_c} & 0 & 0 \\ 0 & 0 & 0 & 0 & 0 & 0 \\ 0 & 0 & 0 & 0 & 0 & 0 \\ 0 & 0 & 0 & 0 & 0 & 0 \\ 0 & 0 & 0 & 0 & 0 & 0 \end{pmatrix} , \label{mats_B}
  \\
  C_{mh} &= \frac12 \begin{pmatrix} 0 & -4 & -6 & 0 \\ 0 & -4 & \frac{N_f}{2N_c} - 6 & \frac{N_f}{4N_c} \\ 0 & -2 & -3 & 0 \\ 0 & 4 & 7 & 0 \\ 1 & 0 & 3 & \frac12 \\ 0 & 4 & 6 & 0 \end{pmatrix} , \qquad
  C_{mm} = \frac{1}{2} \begin{pmatrix} 0 & 4 & -4 & 2 & 0 & -2 \\ -\frac{N_f}{2N_c} & 4 & \frac{N_f}{N_c} - 4 & 2 - \frac{N_f}{2N_c} & \frac{N_f}{2N_c} & -2 \\ 0 & 0 & 4 & 2 & 0 & -1 \\ 0 & -2 & 2 & -1 & 0 & 1 \\ -1 & 0 & 2 & -1 & 1 & 0 \\ 0 & -4 & 4 & -2 & 0 & 2 \end{pmatrix} . \label{mats_C}
\end{align}
\end{subequations}
\end{widetext}

To solve the genuine twist-3 evolution in \eq{evol_split}, we use the rescaled logarithmic variables \cite{Kovchegov:2015pbl, Borden:2023ugd}
\begin{subequations} \label{vars}
\begin{align}
  \eta= \sqrt{\bas}\, \ln \frac{s}{\Lambda^2} \,, \qquad
  s_{ij}= \sqrt{\bas}\, \ln \frac{1}{x_{ij}^2\Lambda^2} \,,
\end{align}
\end{subequations}
with $x_{ij}$ denoting the transverse dipole size with consistutents at transverse positions $\un x_i$ and $\un x_j$. Similarly, below, $\eta'$ and $\eta''$ are the logarithmic variables corresponding to the energy in of the softer dipole daughter in consecutive steps of evolution. The genuine twist-3 evolution in \eq{evol_split}, along with the corresponding neighbor equations are \cite{Kovchegov:2015pbl, Cougoulic:2022gbk, Becker:2026xcp}
\begin{subequations} \label{em_evol}
\begin{align} \label{em_m}
  & \bm m^{\rm gen}(s_{10}, \eta) = \bm g
  \notag \\
  & \hspace{0.3cm} + \int\limits_{s_{10}}^{\eta} d\eta' \int\limits_{s_{10}}^{\eta'} ds_{21} \, B_{mm} \, \bm \Gamma^{\rm gen}(s_{10}, s_{21}, \eta')
  \notag \\
  & \hspace{0.3cm} + \int\limits_0^{s_{10}} ds_{21} \int\limits_{s_{21}}^{\eta - s_{10} + s_{21}} d\eta' \, C_{mm} \, \bm m^{\rm gen}(s_{21}, \eta') \,,
  \\ \label{em_n}
  & \bm \Gamma^{\rm gen}(s_{10}, s_{21}, \eta') = \bm g
  \notag \\
  & \hspace{0.3cm} + \int\limits_{s_{10}}^{\eta'} d\eta'' \!\!\!\!\!\! \int\limits_{\max[s_{10}, \, s_{21} + \eta'' - \eta']}^{\eta''} \!\!\!\!\!\! ds_{32} \, B_{mm} \, \bm \Gamma^{\rm gen}(s_{10}, s_{32}, \eta'')
  \notag \\
  & \hspace{0.3cm} + \int\limits_0^{s_{10}} ds_{32} \int\limits_{s_{32}}^{\eta' - s_{21} + s_{32}} d\eta'' \, C_{mm} \, \bm m^{\rm gen}(s_{32}, \eta'') \,,
\end{align}
\end{subequations}
where again $g$ is a vector of real constants corresponding to the initial conditions. In each equation the first integral on the right-hand side is the UV region and the second the IR region.

Differentiating \eq{em_n}, we can show that $\bm \Gamma^{\rm gen}$ obeys the following partial differential equation \cite{Borden:2023ugd, Borden:2025ehe}
\begin{align} \label{em_pde}
  \left[ \frac{\partial}{\partial s_{21}} \left( \frac{\partial}{\partial s_{21}} + \frac{\partial}{\partial \eta'} \right) + B_{mm} \right] \bm \Gamma^{\rm gen}(s_{10}, s_{21}, \eta') = 0 \,.
\end{align}
The general solution of \eq{em_pde} can be written as an inverse Laplace transform 
\begin{align} \label{em_gensol}
  \bm \Gamma^{\rm gen}(s_{10}, s_{21}, \eta') &= \int \frac{d\omega}{2\pi i} \, e^{\omega(\eta' - s_{21})}
  \notag \\
  & \hspace{-1cm} \times \Big[ e^{\Dpl s_{21}} \, \bm \Gamma^+_\omega(s_{10}) + e^{\Dmi s_{21}} \, \bm \Gamma^-_\omega(s_{10}) \Big] \,,
\end{align}
where $\bm \Gamma^\pm_\omega(s_{10})$ are unknown functions, and $\mathfrak{D}^\pm_\omega$ are the two roots of 
\begin{align}
    \mathfrak{D}^2 - \omega \mathfrak{D} + B_{mm} = 0,
\end{align}
that are functions of $B_{mm}$ and approach $\omega$ and $0$, respectively, as $B_{mm} \to 0$. $\Dpl$ is given by \eq{Dpl}, and $\Dmi = \omega - \Dpl$. Expanding \eq{Dpl} in $B_{mm}$ gives
\begin{align} \label{em_cat}
  (\Dpl)^{-1} = \sum_{k=0}^{\infty} \frac{(2k)!}{k!\,(k+1)!} \, \frac{B_{mm}^k}{\omega^{2k+1}} \,,
\end{align}
whose coefficients are the Catalan numbers. For each eigenvalue $b$ of $B_{mm}$, the series converges for $|\omega|^2 > 4|b|$, and its singularities away from $\omega = 0$ are the branch points $\omega^2 = 4b$ quoted in the main text. For $N_f = 2N_c$, one has $B_{mm}^3 = 0$, the series terminates, and $(\Dpl)^{-1}$ is singular only at $\omega = 0$.

In differentiating \eq{em_n} to obtain \eq{em_pde}, we may have lost constraints carried by the integrals in \eq{em_n}. Therefore, we substitute \eq{em_gensol} back into \eq{em_n}. Using the resulting constraint, as well as the relation
\begin{align}
    \bm \Gamma^{\rm gen}(s_{10}, s_{21} = s_{21}, \eta' = \eta) = \bm m^{\rm gen}(s_{10}, \eta),
\end{align}
which follows from \eq{em_evol}, we solve for the unknown functions $\bm \Gamma^+_\omega$, $\bm \Gamma^-_\omega$ as well as $\bm m^{\rm gen}_{\omega \gamma}$ in terms of the initial conditions $\bm g$ of the evolution. The result for the image is given in \eq{image}.

\end{document}